\documentclass[preprint,12pt,authoryear]{elsarticle}
\usepackage{hyperref}

\usepackage{amssymb}
\usepackage{amsmath}

\usepackage{natbib}
\biboptions{authoryear,round}

\journal{}

\begin{document}

\begin{frontmatter}



\title{Modeling Emotion in German Ordinary Speech}

\author[label1]{Neda Mousavi}
\author[label2]{Felix Burkhardt}
\author[label2,label3,label4]{Björn Schuller}

\affiliation[label1]{organization={Martin Luther University Halle-Wittenberg},
            city={Halle (Saale)},
            country={Germany}}

\affiliation[label2]{organization={audEERING GmbH},
            city={Gilching},
            country={Germany}}

\affiliation[label3]{organization={CHI -- Chair of Health Informatics, TUM University Hospital}, 
            city={Munich},
            country={Germany}}
\affiliation[label4]{organization={GLAM -- Group on Language, Audio, \& Music, Imperial College London}, 
            city={London},
            country={UK}}

\begin{abstract}

Emotion recognition models are typically developed and evaluated using speech recorded under controlled emotional conditions, yet they are increasingly applied to speech produced in broader communicative contexts. This raises the question of how such models respond to speech in which emotion-related cues may be subtle, and not clearly aligned with discrete emotional categories. The present study investigates how emotion-related model outputs are distributed in German speech produced across a range of speaking tasks.

Using the Pertsch corpus, speech data from 30 native German speakers performing seven speaking tasks (formal and informal read speech, conversation, picture description, storytelling, and formal and informal voice messages) were analyzed with the nkululeko toolkit. Emotion-related model outputs were derived from both acoustic and linguistic modalities. Acoustic emotion scores were obtained from a model trained on acted emotional speech corpora, while linguistic scores were inferred using a zero-shot text classification model applied to automatic transcriptions. Rather than assigning discrete labels, model outputs were treated as probabilistic profiles.

The results show that modality is the strongest factor shaping the observed emotion-related profiles. Linguistic models consistently produced higher emotion-to-\textit{neutral} ratios than acoustic models, whereas acoustic representations showed a strong tendency toward the \textit{neutral} category. Task effects were comparatively weaker but varied across emotion categories. Significant modality-by-task interactions further indicated that acoustic and linguistic representations responded differently to communicative context. In addition, substantial speaker-level variability was observed across emotion dimensions. The findings suggest systematic differences in how acoustic and linguistic models respond to task-based speech, while also indicating that communicative context and speaker-specific variation contribute to the structure of emotion-related model outputs.

\end{abstract}

\begin{highlights}
\item Emotion-related model outputs were analyzed in German speech across seven communicative tasks
\item Acoustic and linguistic modalities produced systematically different probability distributions
\item Acoustic models showed a strong tendency toward \textit{neutral}, whereas linguistic outputs were more evenly distributed
\item Modality effects were stronger and more consistent than task-related effects across emotion categories
\item Substantial speaker-level variability was observed across all emotion dimensions
\end{highlights}


\end{frontmatter}



\section{Introduction}
Research into emotional expression in speech has become a central topic in affective computing, based on the assumption that vocal sounds convey extensive information about speakers’ inner states and communicative intentions \citep{schuller2018age}. Speech-based emotion recognition plays an important role in a wide range of applications, including human-computer interaction, clinical diagnostics, and behavioral modeling. As highlighted in recent literature reviews, this field of research has evolved rapidly: the focus has shifted from domain-specific acoustic features to data-driven and self-learning representations, as well as to transfer learning approaches \citep{schuller2021review}. These developments reflect a broader shift toward modeling emotional expression in speech as a complex, multi-dimensional phenomenon.

Over the past three decades, research in this area has expanded across multiple domains, including perceptual, developmental, clinical, and technological perspectives \citep{larrouy2025sound}. Studies have shown that listeners can reliably infer emotional states from vocal cues \citep{sauter2013children} and that affective vocalization plays a central role in communication across the lifespan \citep{lima2014ear, wermke2021melody}. In clinical contexts, impairments in the perception and production of emotional prosody have been documented in various populations, including individuals with neurological and developmental conditions \citep{rosenblau2017emotional, cummins2015review}. Moreover, advances in speech technology have made automatic emotion recognition increasingly relevant for applications in human–computer interaction, healthcare, and education \citep{eyben2010emotion, lakomkin2018robustness}.
 
Research on emotion has explored a wide range of representational dimensions, including voice, linguistic content, facial expression, gesture, and physiological signals. At the same time, a central conceptual challenge concerns how emotion itself is represented and inferred from these different behavioral signals. Emotions are not directly observable but are typically inferred through acoustic, linguistic, and other expressive patterns in behavior \citep{schuller2021review}. Within speech research in particular, early work emphasized prosody as a primary channel for vocal affect, linking variation in pitch, intensity, and temporal organization to underlying emotional states \citep{scherer1986vocal, murray1993toward}. An important benchmark was the study by \citet{banse1996acoustic}, in which a broad range of acoustic parameters was systematically linked to different emotional categories, providing one of the first comprehensive quantitative analyses of emotional prosody. This line of research laid the foundation for subsequent studies aimed at identifying acoustic correlates of emotional expression and modeling how emotional information is encoded and perceived in speech \citep{murray1993toward, banse1996acoustic, eyben2010towards, eyben2016geneva}.

However, as reviewed by \citet{larrouy2025sound}, the field has progressively expanded beyond these early descriptors. Research has incorporated a broader range of features, including voice quality measures, temporal and rhythmic patterns, and dynamic contour-based representations of speech. In addition, other types of information have been considered, including phonetic, lexical, and mixed linguistic–acoustic cues. This expansion reflects a growing recognition that emotional expression in speech is not captured by isolated acoustic features alone but emerges from complex interactions across multiple levels of the signal.

At the same time, the relation between acoustic features and emotional states remains difficult to characterize. Even large-scale analyses have shown that the mapping between acoustics and emotion is not governed by a single stable pattern. Instead, it varies across datasets, speakers, and cultural contexts. For example, \citet{van2023modelling}, using a large multilingual dataset of emotional speech, demonstrated that models incorporating individual and cultural variation outperform models that assume a single global mapping between acoustic features and emotion categories. These findings suggest that emotional prosody is inherently variable and context-dependent, and that simplified or universal mappings may have limited explanatory power.

In this line of research, emotion-related information has long been investigated not only in the acoustic signal, that is, how something is said, but also in linguistic content, including lexical choice, semantic structure, and discourse context. This reflects the view that affective meaning emerges across multiple representational layers rather than from a single source of information alone \citep{schuller2018speech, atmaja2022survey}. Recent work on large language models and sentiment analysis has further highlighted the growing role of linguistic representations in modeling subjective and affective information across a broad range of sentiment analysis tasks and domains \citep{zhang2023empirical}. The distinction is particularly relevant for speech produced under ordinary communicative conditions, where emotional expression may be less strongly marked acoustically while remaining more evident in the content of what is said.

The representation of emotions also depends on the theoretical frameworks used to conceptualize emotional experiences. Different theoretical frameworks have been proposed to describe emotional experience, most prominently categorical approaches, which assume a limited set of discrete emotions \citep{ekman1992argument}, and dimensional approaches, which describe emotions along continuous axes such as arousal and valence \citep{posner2005circumplex}. While categorical models are widely used in emotion recognition research, they do not fully capture the variability and ambiguity of emotional expression in natural communication. The literature indicates that individuals often experience multiple emotional states simultaneously, and psychologists have explored the structures and nuances of mixed emotions (e.g., \citet{kreibig2017understanding}. Within the vast spectrum of human emotions, approximately 34,000 variations have been identified \citep{plutchik2001nature}. This has led to increasing interest in approaches that treat emotion as graded or distributed rather than strictly categorical, especially when analyzing speech produced in everyday contexts.

Another methodological aspect in the study of emotional speech concerns the type of speech material used for analysis. Emotional speech datasets differ considerably in how emotional expression is produced and recorded, ranging from acted portrayals of predefined emotional states \citep{banziger2003there} to more naturalistic forms of speech that aim to capture spontaneous or less controlled emotional expression in communicative contexts \citep{devillers2005challenges}.

A large proportion of existing research on emotional speech has relied on controlled datasets in which speakers either express predefined emotional states or participate in elicitation paradigms designed to evoke specific emotions. These corpora have been instrumental in identifying acoustic correlates of emotional expression and in developing computational models. However, they represent communicative situations in which emotions are produced intentionally and often in prototypical or exaggerated forms. As discussed in \citet{larrouy2025sound}, such recordings may reflect culturally shared stereotypes of emotional expression and differ from spontaneous speech in both their acoustic structure and variability. 

While acted speech allows for experimental control and balanced datasets, it has been widely criticized for its tendency to produce exaggerated and stereotypical expressions that may lack ecological validity \citep{batliner2000desperately, douglas2003emotional, parada2020demos}. In contrast, natural speech is often considered more authentic, but it introduces its own challenges, including lower acoustic quality due to background noise, overlapping speakers, and less controlled recording conditions \citep{parada2020demos}. Moreover, naturally occurring emotions are often complex, mixed, and context-dependent, which complicates their categorization into discrete emotional labels \citep{devillers2005challenges}. Increasing ecological validity introduces additional methodological challenges related to contextual bias, class imbalance, annotation complexity, and variability across speakers and interactional settings \citep{lotfian2017building}. 

An additional complication is the so-called observer paradox \citep{labov1972some}, whereby individuals may alter their behavior when they are aware of being recorded. Attempts to avoid this issue by concealing recordings raise ethical concerns, particularly regarding privacy. As an intermediate approach, some emotional speech databases employ Mood Induction Procedures (MIPs), which are designed to elicit specific emotional states under controlled conditions while preserving a greater degree of naturalness than fully acted speech \citep{westermann1996relative,parada2020demos}. These procedures often involve exposing participants to emotional stimuli such as images, videos, or music, or asking them to recall and describe personal experiences \citep{banse1996acoustic}.

Beyond these general distinctions, the construction of emotional speech databases is shaped by several additional factors. These include the interaction setting (e.g., monologue, dyadic interaction, or group discussion) and the elicitation method, which may range from highly structured tasks such as script reading to more spontaneous formats such as improvisation \citep{chien2024differential}. Each of these design choices affects the authenticity, variability, and interpretability of the resulting data. Consequently, existing corpora span a continuum from controlled laboratory settings (e.g., EMODB \citep{Burkhardt2005EmoDB, burkhardt2025emodb}, IEMOCAP \citep{busso2008iemocap}, MSP-IMPROV \citep{busso2016msp}) to more naturalistic recordings (e.g., VAM \citep{grimm2008vera}, MSP-Podcast \citep{busso2025msp}, MSP-Conversation \citep{martinez2020msp}).

Within German emotional speech research, existing German emotional speech corpora include both acted recordings of predefined emotional categories and speech collected in more naturalistic or interaction-based contexts. One of the most widely used resources is the Berlin Emotional Speech Database (EmoDB; \citet{Burkhardt2005EmoDB, burkhardt2025emodb}), which consists of acted portrayals of prototypical emotional states. Other paradigms have used pseudo-utterances that preserve phonotactic structure while minimizing lexical meaning, thereby encouraging recognition to rely primarily on vocal–prosodic cues \citep{pell2009factors}. More naturalistic and interaction-oriented material has also been collected in media, conversational, and human–machine interaction settings, such as the Vera am Mittag corpus \citep{grimm2008vera}, the SEWA database \citep{kossaifi2019sewa}, and speech data from human–machine interaction \citep{Wahlster2000VerbmobilFO}. These corpora extend emotion research beyond highly controlled laboratory conditions by incorporating more spontaneous interaction, multimodal behavior, and broader demographic variation.

Altogether, developments in emotion recognition research have provided increasingly sophisticated tools for modeling affective behavior in speech. At the same time, an important question concerns how such models behave when applied to speech that is not explicitly emotional in nature. In everyday communicative situations, speakers do not necessarily produce speech to express clear or prototypical emotional states. Nevertheless, affective information still forms part of communicative behavior and may influence speech through prosody, lexical choice, emphasis, speaking style, or interpersonal stance. Unlike acted or intentionally elicited emotional speech, however, these cues are often subtle, context-dependent, and distributed across multiple layers of communication rather than expressed as clearly separable categories. As a result, emotion-related patterns in ordinary speech may not align neatly with predefined emotion labels and may vary substantially across speakers and communicative contexts. This raises the question of how emotion-recognition models trained on acted or elicited emotional corpora respond to speech produced under more ordinary communicative conditions.

With this background, the present study investigates how emotion-related patterns emerge in German speech produced across different communicative tasks. The analysis is based on a corpus designed to elicit a range of communicative speaking styles rather than explicit emotional expression. Instead of focusing on speech in which emotions are intentionally portrayed or experimentally induced, the study examines how emotion-recognition models respond to speech produced under varying communicative conditions. The resulting model outputs are therefore interpreted not as direct indicators of speakers’ emotional states, but as probabilistic profiles reflecting how emotion-related information is recognized across different communicative contexts.

More specifically, the study investigates how emotion-related model outputs vary across communicative tasks and whether these patterns differ between acoustic and linguistic modalities. In addition, the analysis examines the extent to which variability in model-derived emotion scores is associated with speaker-specific differences. By jointly considering modality, communicative context, and speaker-level variation within a common analytical framework, the study aims to provide insight into how emotion-recognition models behave when applied to speech that is not explicitly designed to convey emotion.

The analysis therefore addresses three questions:
(1) How do emotion-related model outputs vary across speaking tasks in ordinary German speech?
(2) How do these patterns differ between acoustic and linguistic modalities?
(3) How is variability in emotion scores distributed across speakers?

\section{Materials and Methods}

\subsection{Material}
The present study focuses on emotional expression in ordinary speech. In order to investigate emotional expression in ordinary speech, it is necessary to analyze speech produced across a range of communicative situations. Ideally, such data would be obtained directly from everyday interactions. In practice, however, collecting natural speech on a large scale presents substantial practical and ethical challenges. Continuous real-world recording is difficult to implement, may raise privacy concerns, and often results in data that are unsuitable for detailed acoustic analysis because of uncontrolled recording conditions and background noise. For this reason, many studies rely on task-based research designs, in which speakers are instructed to produce language in structured communication scenarios that are modeled after natural contexts while also allowing for controlled data collection \citep{faitaki2019oral}. Rather than treating laboratory speech as inherently artificial, several authors argue that its usefulness depends primarily on task design and on whether the tasks evoke meaningful communicative behavior \citep{xu2010defense,wagner2015defense}. When carefully constructed, such corpora can therefore provide speech that reflects different communicative functions while remaining suitable for systematic linguistic and acoustic analysis.

The speech material analyzed in the present study was drawn from the Pertsch corpus \citep{Mousavi2025, Mousavi2026Pertsch}, a German–Persian speech corpus designed to capture speech across a range of elicitation tasks under controlled recording conditions. The present analysis focuses exclusively on the German subset of the corpus. This subset comprises recordings from 30 native speakers of German (15 female, 15 male) aged between 18 and 40 years ($M = 24.8$, $SD = 3.47$). All participants reported German as their first language, and no substantial regional dialect influence was noted. During the recording sessions, the researcher was physically present and acted as a listener, creating a more interaction-oriented and communicative setting despite the laboratory conditions.

The corpus includes seven speaking tasks designed to represent different communicative contexts and levels of speech planning. The first two tasks involve read speech produced under relatively controlled conditions. Participants read aloud two stylistically contrasting texts: a formal news report written in an objective journalistic style and an informal cooking recipe characterized by a more conversational and instructional tone. The texts were comparable in length.

Three additional tasks were designed to elicit more spontaneous monologic speech with differing degrees of structure. In the conversation task, participants spoke about their favorite food, describing its preparation, consumption habits, and personal preferences. In the picture description task, participants described a visually rich image depicting a man having breakfast in a cluttered room accompanied by four cats. In the storytelling task, participants narrated a personal childhood memory, typically recalling a summer vacation, thereby eliciting autobiographical narrative speech.

The final two tasks consist of voice-message recordings intended to simulate goal-directed communication in imagined interactional settings with different levels of formality. In the informal condition, participants recorded a message inviting a friend to a party, including practical details such as time and location. In the formal condition, they recorded a request to a professor asking for a letter of recommendation. Only the general communicative scenario was specified; participants were encouraged to complete the messages in their own style and to include details they considered appropriate.

Recordings were conducted under laboratory conditions at Martin Luther University Halle–Wittenberg and Goethe University Frankfurt am Main. All audio was recorded in mono at a sampling rate of 44.1\,kHz and a resolution of 16\,bit, and stored as uncompressed WAV files. The same recording setup was used in both laboratories, consisting of an Olympus digital recorder combined with a head-mounted microphone positioned on the right side of the participant’s face at a fixed distance. Participants completed all tasks in a fixed order within a single recording session lasting approximately 20--30 minutes.

\subsection{Emotion recognition pipeline}
The analysis was implemented using the nkululeko toolkit \citep{burkhardt2025nkululeko}. The pipeline does not aim to recover speakers’ true emotional states, but rather to analyze how established emotion-recognition models respond to ordinary speech across different communicative contexts. 

In the absence of ground-truth emotion labels and without explicitly elicited emotional states, emotion-related information cannot be directly observed but must instead be inferred from the speech signal. To address this, the analysis considers two complementary modalities: acoustic information derived from the speech signal and linguistic information derived from the spoken content.

\subsubsection{Segmentation and data preparation}

The original recordings were first converted into a standardized audio format (16\,kHz, mono, WAV)
using the resampling functionality provided by the nkululeko toolkit. This ensured compatibility across all subsequent processing steps and reduced variability due to recording conditions.

A central methodological decision concerns the temporal units over which emotion-related information is analyzed. Emotional expression unfolds over time, and its interpretation depends on the amount of available acoustic context. Evidence from auditory gating studies shows that listeners can recognize emotions from relatively short excerpts, but that recognition becomes more stable as additional information is integrated \citep{pell2011emotional, nordstrom2019time}).

In the present study, speech segmentation was performed using the built-in voice activity detection (VAD) module in nkululeko, which is based on the Silero model \citep{Silero_VAD}. The segmentation procedure automatically divided each recording into contiguous speech segments based on detected speech activity. A minimum segment duration threshold of approximately 2 seconds was applied, resulting in segments that typically span several seconds and contain sufficient temporal context for emotion-related analysis. The VAD implementation followed the default configuration provided by the nkululeko toolkit.

The segmentation procedure resulted in a total of 2,276 speech segments across all speakers and tasks. To provide an overview of the dataset after segmentation, Table~\ref{tab:dataset_summary} summarizes the distribution of segments across speaking tasks, along with basic duration statistics. All 30 speakers contributed data to each task, ensuring a consistent structure across conditions. However, the number of resulting segments varies across tasks, reflecting differences in speech production patterns and segmentation outcomes.

\begin{table}
\centering
\caption{Overview of the segmented dataset across speaking tasks. All tasks include recordings from 30 speakers.}
\label{tab:dataset_summary}

\begin{tabular}{lrrrrr}
\hline
Task & Segments & Mean (s) & SD & Min (s) & Max (s) \\
\hline
Read formal         & 342  & 4.30 & 2.07 & 2.01 & 11.90 \\
Read informal       & 266  & 3.80 & 1.78 & 2.01 & 12.00 \\
Conversation        & 331  & 3.75 & 1.81 & 2.01 & 10.56 \\
Picture desc.       & 372  & 3.45 & 1.55 & 2.01 & 11.36 \\
Storytelling        & 518  & 3.90 & 1.92 & 2.01 & 11.74 \\
Msg. informal       & 185  & 4.30 & 2.05 & 2.01 & 11.71 \\
Msg. formal         & 262  & 4.30 & 2.01 & 2.01 & 11.77 \\

\hline
\end{tabular}
\end{table}

As shown in Table~\ref{tab:dataset_summary}, the number of segments ranges from 185 in the informal message condition to 518 in the storytelling task. More spontaneous and less constrained tasks, such as storytelling (518 segments) and picture description (372 segments), yielded a higher number of segments compared to more structured conditions such as informal messages (185 segments) and formal messages (262 segments).

Segment durations are relatively comparable across tasks, with mean values ranging between 3.45 seconds (picture description) and 4.30 seconds (read formal, message informal, and message formal conditions). The minimum segment duration is 2.01 seconds across all tasks, reflecting the lower threshold imposed during segmentation. This indicates that the segmentation procedure produces units of similar temporal scale across conditions while still capturing task-specific differences in speech organization.

\subsubsection{Automatic transcription}
Because segmentation was performed at the sub-utterance level, new transcriptions were required for each segment. Automatic speech recognition (ASR) was therefore applied using the Whisper model \citep{radford2023robust}, integrated within the nkululeko framework.

The resulting transcriptions were used as input for the linguistic emotion analysis. No manual correction was applied, allowing the pipeline to remain fully automatic and reproducible.

\subsubsection{Acoustic emotion modeling}
To derive emotion-related representations from the acoustic signal, a supervised emotion-recognition model was trained on external emotional speech corpora. The training data consisted of the Berlin Emotional Speech Database EmoDB \citep{Burkhardt2005EmoDB} and the Italian EMOVO corpus \citep{costantini2014emovo}. Emotion labels from both corpora were mapped onto a common set of five categories: happy, angry, sad, scared, and neutral.

Acoustic feature representations were extracted using a pretrained wav2vec 2.0 model, as implemented in the nkululeko toolkit. The model is described in \citet{wagner_dawn} and is itself finetuned on emotional dimensions (arousal, valence, dominance), based on the MSP-Podcast database \citep{busso2025msp}. These representations capture high-level speech characteristics learned from large-scale audio data and have been shown to be effective for downstream speech classification tasks.

On top of these features, a feedforward neural network (multi-layer perceptron) was trained for emotion classification. The model consisted of two hidden layers with 1024 and 64 units, respectively, and was trained with batch-size 8 and learning rate 0.0001 for up to 100 epochs with early stopping (patience = 10).

\begin{figure}[t]
    \centering
    \includegraphics[width=0.75\linewidth]{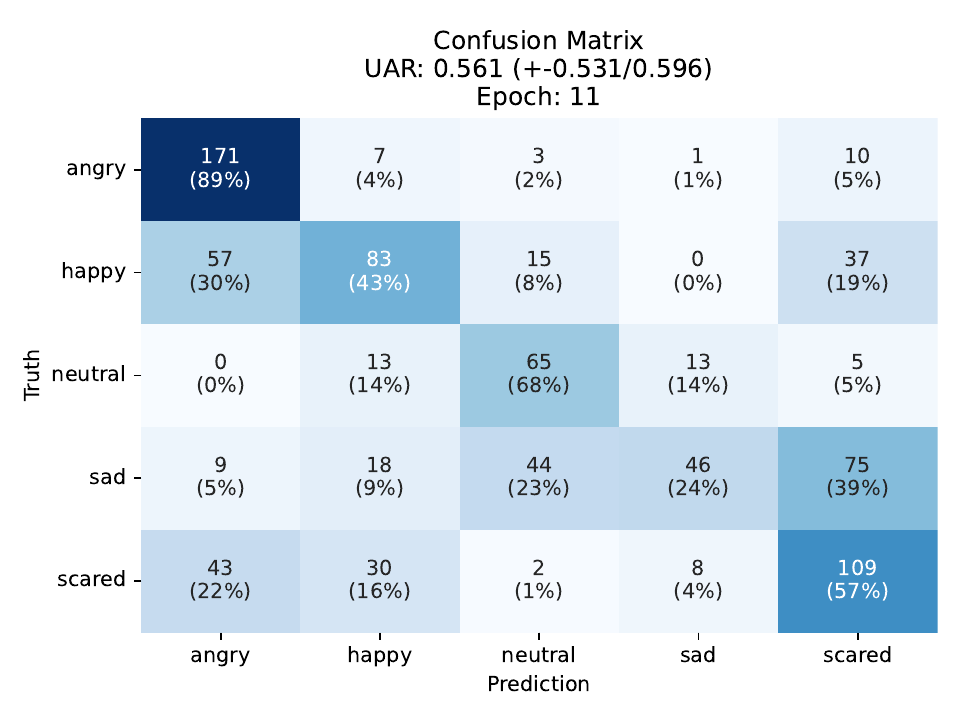}
    \caption{
    Confusion matrix for the acoustic emotion-recognition model evaluated on the external RAVDESS corpus. 
    The model achieved an Unweighted Average Recall (UAR) of 0.56 across the five emotion categories. 
    Higher recognition performance was observed for \textit{angry} and \textit{scared}, whereas \textit{sad} showed stronger overlap with other categories.
    }
    \label{fig:confusion_matrix}
\end{figure}

To provide an external reference point for the acoustic emotion model, additional evaluation was performed on the RAVDESS emotional speech corpus \citep{livingstone2018ryerson}. The model achieved an Unweighted Average Recall (UAR) of 0.56 across the five emotion categories. Figure~\ref{fig:confusion_matrix} shows the corresponding confusion matrix.
The model can be downloaded and tried at Huggingface\footnote{\url{https://huggingface.co/felixbur/modelingEmotionInGermanOrdinarySpeech}}.

\subsubsection{Linguistic emotion modeling}

Emotion-related information from the linguistic modality was derived from the automatic transcriptions using a zero-shot text classification approach. Specifically, the pre-trained model \texttt{joeddav/xlm-roberta-large-xnli} was used to estimate the semantic compatibility between each segment and the same set of five emotion categories (\textit{happy}, \textit{angry}, \textit{sad}, \textit{scared}, \textit{neutral}). Zero-shot approaches have shown competitive performance in sentiment and emotion analysis tasks across different domains and classification settings \citep{zhang2024sentiment}.

For each segment, the model outputs a distribution of scores across the candidate labels. These scores were interpreted as graded indicators of emotion-related meaning in the textual content.

\section{Exploratory analysis of emotion-related score distributions}

The outputs of the acoustic and linguistic models were combined into a unified segment-level dataset. Each segment is associated with speaker identity, speaking task, segment duration, and transcription text, as well as two sets of emotion-related scores derived from the acoustic and linguistic modalities.

For each segment, the models produce a probability distribution over five categories (\textit{happy}, \textit{sad}, \textit{neutral}, \textit{scared}, and \textit{angry}). These scores reflect the relative weighting assigned by the models to each category and sum to one. 

For the linguistic modality, these probabilities are directly produced by the zero-shot classification model, whereas for the acoustic modality, raw model logits are transformed into probabilities using a softmax function. The resulting probability distributions provide a way to examine how the two models respond to ordinary speech across speakers and communicative contexts.

\begin{figure}[h]
    \centering
    \includegraphics[width=\linewidth]{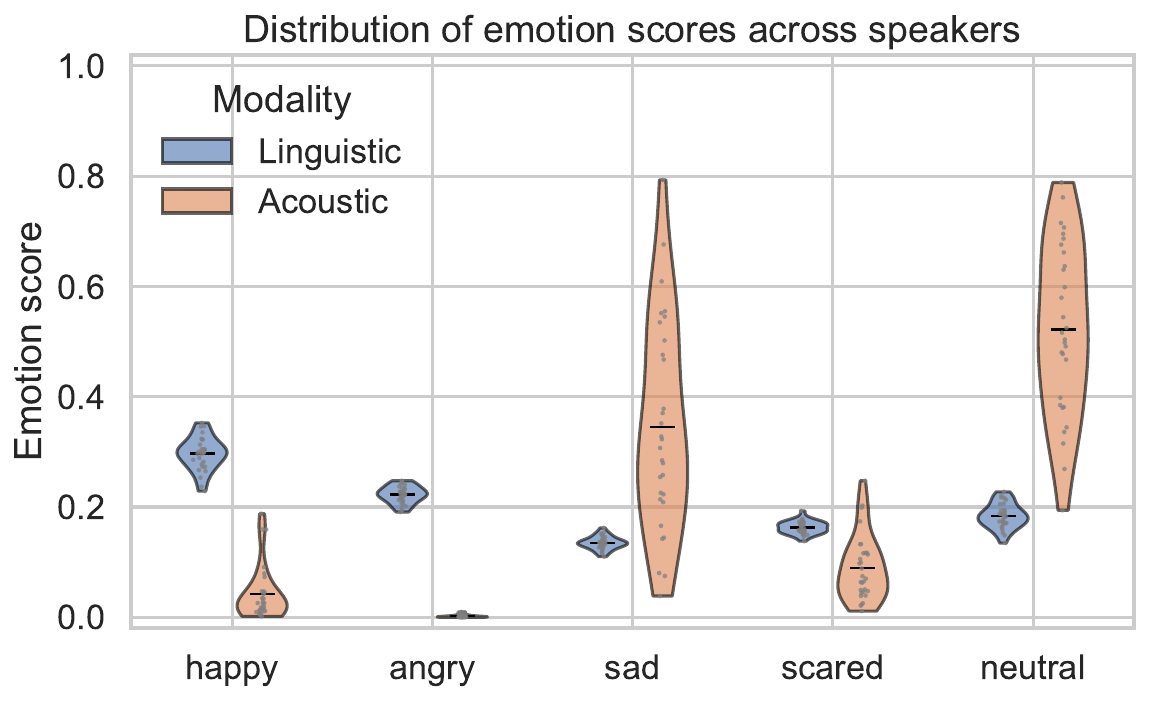}
    \caption{Distribution of model-generated emotion-related probabilities across speakers for the linguistic and acoustic modalities. Each violin represents the distribution of speaker-level mean probabilities for a given category, with individual speakers shown as grey dots.}
    \label{fig:emotion_dist}
\end{figure}

As a first step, the distributions of the model-generated emotion-related scores were explored descriptively for both modalities. Figure~\ref{fig:emotion_dist} shows the distribution of speaker-level mean probabilities for each emotion category, with individual data points representing speaker-level averages. Although the corpus does not contain ground-truth emotion annotations, these distributions remain informative for examining how different emotion-recognition models respond to ordinary speech. Rather than interpreting the outputs as direct indicators of speakers’ emotional states, the analysis focuses on the structure and variability of the model-generated probability profiles across speakers and communicative contexts.

The figure illustrates differences in the output behavior of the two models when applied to ordinary speech. Linguistic probabilities are relatively tightly distributed across speakers, indicating comparatively stable lexical-semantic model responses across communicative contexts. In contrast, the acoustic model exhibits substantially greater variability across speakers, particularly for the \textit{sad} and \textit{neutral} categories. Moreover, the acoustic model assigns consistently low probabilities to \textit{angry}, while \textit{neutral} receives comparatively high probability mass across speakers.

The descriptive patterns suggest that the acoustic model responds to ordinary speech in a more variable and skewed manner, whereas the linguistic model produces comparatively more stable and balanced probability distributions.

\begin{figure}[h]
    \centering
    \includegraphics[width=\linewidth]{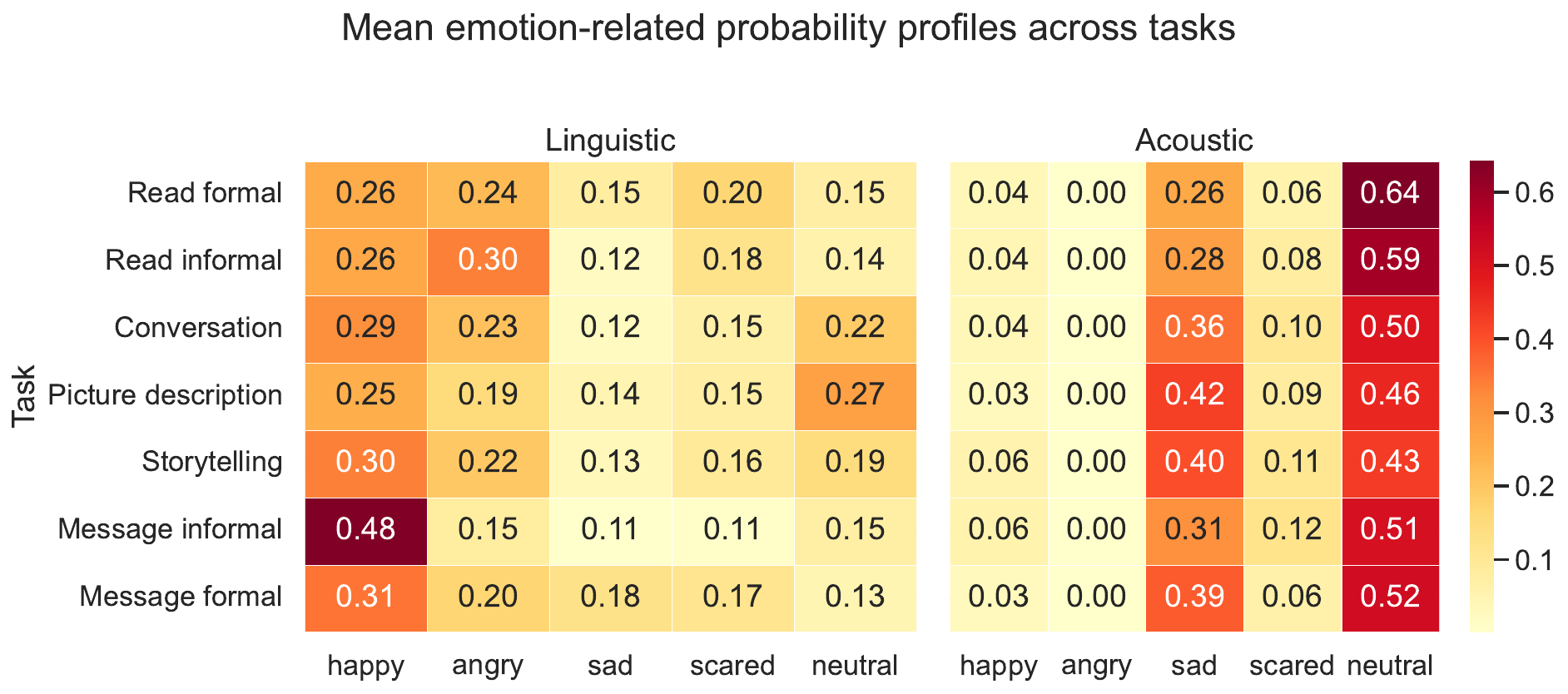}
    \caption{Mean model-generated probability profiles across speaking tasks for the linguistic and acoustic modalities. Values represent mean probabilities for each category within each task. Minor deviations from a total of 1 are due to rounding.}
    \label{fig:heatmap}
\end{figure}

To examine whether these patterns vary across communicative contexts, Figure~\ref{fig:heatmap} presents the mean probability profiles across speaking tasks for both modalities.

The heatmap further highlights differences in the response characteristics of the two models. Linguistic probability distributions remain relatively stable across tasks, with only moderate variation in the relative prominence of individual categories. In contrast, the acoustic model exhibits stronger task-dependent variation, particularly in the \textit{sad} and \textit{neutral} dimensions.

Across all tasks, the acoustic model allocates a large proportion of probability mass to \textit{neutral}, whereas the linguistic model distributes probabilities more evenly across categories. Task-related differences are present in both modalities, although the overall contrast between acoustic and linguistic model behavior appears stronger than the differences between speaking tasks.

These descriptive observations suggest that modality substantially shapes model-based emotion representations in ordinary speech. They also indicate that the two models differ in their sensitivity to communicative context and speaker variability. These patterns motivate the subsequent statistical analyses, which examine modality-, task-, and speaker-related variation more formally.

\section{Statistical modeling}

All analyses were performed using the R Statistical Software \citep{Rcore2026} and RStudio \citep{Rstudio2026}. Each observation corresponds to a speech segment produced by a given speaker in a given task and evaluated separately for the acoustic and linguistic modalities. The resulting dataset therefore has a hierarchical structure with repeated observations across speakers.

Emotion-related information was represented as compositional probability vectors over all of the five emotion categories (\textit{happy}, \textit{angry}, \textit{sad}, \textit{scared}, and \textit{neutral}), such that the probabilities for each segment and modality sum to one. Because compositional data violate the independence assumptions of standard linear modeling, additive log-ratio (ALR) transformation was applied prior to statistical analysis.

For each emotion category, ALR scores were computed relative to the \textit{neutral} category as follows:

\[
ALR_{emotion} = \log \left( \frac{p_{emotion}}{p_{neutral}} \right),
\]

where $p_{emotion}$ denotes the probability associated with a given emotion category and $p_{neutral}$ denotes the probability assigned to the \textit{neutral} category. This transformation allows the analysis of relative emotion prominence while accounting for the compositional dependency structure of the probability distributions.

Because logarithmic transformation is undefined for zero values, probabilities equal to zero were replaced by a small constant ($10^{-6}$), followed by renormalization to preserve the compositional structure.

Separate linear mixed-effects models were then fitted for each ALR-transformed emotion dimension using the \texttt{lme4} and \texttt{lmerTest} packages \citep{bates2015lme4, kuznetsova2017lmertest}. Fixed effects included modality, task, and their interaction. Speaker was included as a random intercept to account for repeated observations across participants.

The model structure can be expressed as follows:

\[
ALR_{emotion} \sim \text{Modality} * \text{Task} + (1 \mid \text{Speaker}).
\]

Model summaries were used to assess the effects of modality, task, and their interaction on emotion-related representations, based on fixed-effect estimates, standard errors, and associated significance tests. Acoustic modality and the formal reading task (\textit{rf}) were treated as reference levels. Fixed effects were evaluated using Type III analysis of variance with Satterthwaite’s approximation for denominator degrees of freedom, as implemented in the \texttt{lmerTest} package. Model estimates, standard errors, and significance tests were used to assess the effects of modality, task, and their interaction on emotion-related representations.

\subsection{Happy}

For the \textit{happy} category, a strong main effect of modality was observed. Relative to the acoustic modality, the linguistic modality showed a substantially higher \textit{happy}-to-\textit{neutral} ratio in the reference condition, formal reading ($\beta = 4.74$, $p < .001$). This indicates that \textit{happy} was relatively more prominent compared to \textit{neutral} in the linguistic representation than in the acoustic representation.

 Task effects were significant overall ($F(6,4513.6) = 31.51$, $p < .001$). Compared to formal reading, informal reading ($\beta = 0.49$, $p < .001$), conversation ($\beta = 0.22$, $p = .049$), and informal messages ($\beta = 0.79$, $p < .001$) showed higher \textit{happy}-to-\textit{neutral} ratios in the acoustic modality. Picture description, storytelling, and formal messages did not differ significantly from formal reading.

The modality-by-task interaction was significant ($F(6,4509.0) = 7.13$, $p < .001$), indicating that the difference between acoustic and linguistic representations varied across tasks. The linguistic advantage was reduced in conversation ($\beta = -0.47$, $p = .003$), picture description ($\beta = -0.59$, $p < .001$), and storytelling ($\beta = -0.35$, $p = .016$). The interaction for formal messages showed only a marginal tendency ($\beta = 0.31$, $p = .067$).

Speaker-level variability was moderate (SD = 0.59), indicating systematic differences between speakers in the relative prominence of \textit{happy} compared to \textit{neutral} across modalities and tasks.

\subsection{Angry}

For the \textit{angry} category, modality had the strongest effect. The linguistic modality showed a much higher \textit{angry}-to-\textit{neutral} ratio than the acoustic modality in formal reading ($\beta = 7.77$, $p < .001$). This reflects the very low acoustic \textit{angry}-to-\textit{neutral} ratio and the comparatively stronger relative representation of \textit{angry} in the linguistic model.

A significant main effect of task was observed ($F(6,4512.6) = 28.97$, $p < .001$). Compared to formal reading, informal reading ($\beta = 0.23$, $p = .045$) and informal messages ($\beta = 0.43$, $p < .001$) showed higher \textit{angry}-to-\textit{neutral} ratios in the acoustic modality, whereas picture description showed a lower ratio ($\beta = -0.38$, $p < .001$). Conversation, storytelling, and formal messages did not differ significantly from formal reading.

The modality-by-task interaction was also significant ($F(6,4509.0) = 9.17$, $p < .001$). The difference between linguistic and acoustic representations was reduced in conversation ($\beta = -0.34$, $p = .023$), picture description ($\beta = -0.48$, $p = .001$), and informal messages ($\beta = -0.85$, $p < .001$). These results indicate that the large linguistic advantage for \textit{angry} was not constant across communicative contexts.

Speaker-level variability was moderate (SD = 0.64), indicating substantial between-speaker differences in the relative prominence of \textit{angry} compared to \textit{neutral}.

\subsection{Sad}

For the \textit{sad} category, the linguistic modality showed a higher \textit{sad}-to-\textit{neutral} ratio than the acoustic modality in formal reading ($\beta = 1.58$, $p < .001$). Thus, in the reference condition, \textit{sad} was relatively more prominent compared to \textit{neutral} in the linguistic representation.

Task-related differences were significant ($F(6,4512.9) = 15.58$, $p < .001$). Compared to formal reading, conversation ($\beta = 1.02$, $p < .001$), picture description ($\beta = 1.41$, $p < .001$), storytelling ($\beta = 1.21$, $p < .001$), informal messages ($\beta = 0.58$, $p < .001$), and formal messages ($\beta = 1.00$, $p < .001$) showed higher \textit{sad}-to-\textit{neutral} ratios in the acoustic modality. The effect for informal reading was marginal ($\beta = 0.22$, $p = .068$).

The modality-by-task interaction was significant ($F(6,4509.0) = 42.90$, $p < .001$). The linguistic advantage observed in formal reading was reduced in conversation ($\beta = -1.48$, $p < .001$), picture description ($\beta = -2.03$, $p < .001$), storytelling ($\beta = -1.54$, $p < .001$), informal messages ($\beta = -1.09$, $p < .001$), and formal messages ($\beta = -0.65$, $p < .001$). This indicates that acoustic and linguistic representations of \textit{sad} differed strongly across tasks.

Speaker-level variability was relatively high (SD = 0.66), suggesting considerable between-speaker differences in the relative prominence of \textit{sad} compared to \textit{neutral}.

\subsection{Scared}

For the \textit{scared} category, the linguistic modality showed a substantially higher \textit{scared}-to-\textit{neutral} ratio than the acoustic modality in formal reading ($\beta = 3.69$, $p < .001$). This indicates that the linguistic model assigned a greater relative prominence to \textit{scared} compared to \textit{neutral} in the reference condition.

A significant main effect of task was observed ($F(6,4515.7) = 9.62$, $p < .001$). All tasks showed higher \textit{scared}-to-\textit{neutral} ratios than formal reading in the acoustic modality: informal reading ($\beta = 0.81$, $p < .001$), conversation ($\beta = 1.03$, $p < .001$), picture description ($\beta = 0.94$, $p < .001$), storytelling ($\beta = 1.09$, $p < .001$), informal messages ($\beta = 1.31$, $p < .001$), and formal messages ($\beta = 0.68$, $p < .001$).

The modality-by-task interaction was also significant ($F(6,4509.0) = 42.09$, $p < .001$). All interaction terms were negative and significant, showing that the difference between linguistic and acoustic representations was reduced in all tasks relative to formal reading. This reduction was especially pronounced in informal messages ($\beta = -1.92$, $p < .001$), picture description ($\beta = -1.78$, $p < .001$), conversation ($\beta = -1.63$, $p < .001$), and storytelling ($\beta = -1.51$, $p < .001$).

Speaker-level variability was smaller than for the other emotion dimensions (SD = 0.45), indicating comparatively less between-speaker variation in the relative prominence of \textit{scared} compared to \textit{neutral}.

\subsection{Summary of the results}

\begin{figure}[h]
    \centering
    \includegraphics[width=\linewidth]{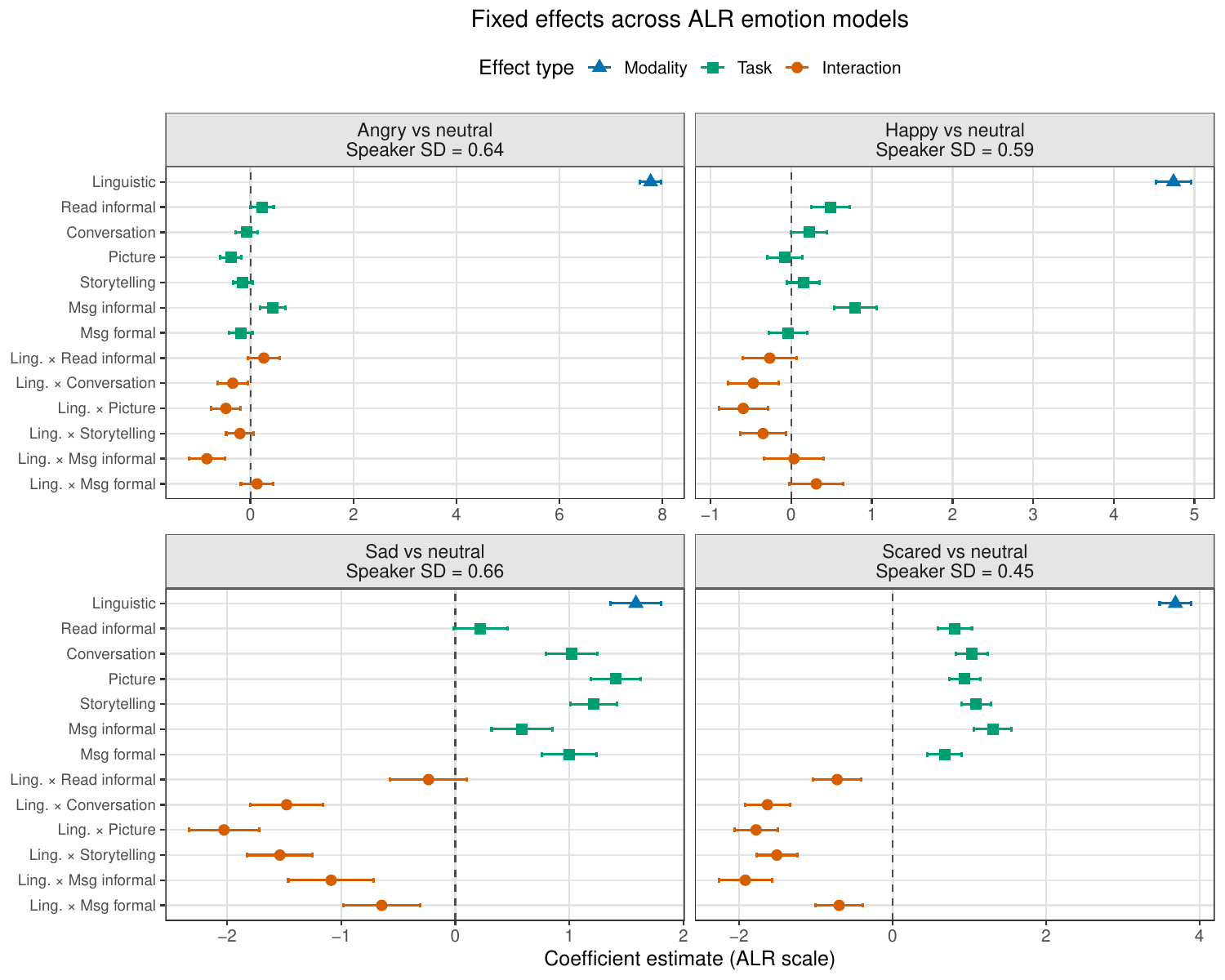}
    \caption{Fixed-effect estimates and 95\% confidence intervals from the additive log-ratio mixed-effects models for each emotion dimension. Coefficients are shown separately for modality, task, and modality-by-task interaction effects. Positive values indicate higher emotion-to-\textit{neutral} ratios. Speaker-level random-effect standard deviations are reported in each panel.}
    \label{fig:p_coef_all}
\end{figure}

Figure~\ref{fig:p_coef_all} summarizes the fixed-effect estimates and speaker-level variability obtained from the additive log-ratio mixed-effects models across emotion categories. Across all models, modality emerged as the strongest and most consistent predictor, indicating systematic differences between linguistic and acoustic emotion-related representations relative to the \textit{neutral} category. The modality effect was particularly large for \textit{angry}, \textit{happy}, and \textit{scared}, whereas it was comparatively smaller for \textit{sad}. Task effects varied across emotion categories, with \textit{sad} and \textit{scared} showing the strongest positive task-related shifts relative to the reference condition, suggesting greater contextual modulation in the corresponding model representations. In contrast, \textit{happy} and \textit{angry} displayed more limited and selective task-related changes.

For \textit{sad} and \textit{scared}, most interaction coefficients were strongly negative, indicating that the higher emotion-to-\textit{neutral} ratios observed for the linguistic modality in the reference condition became substantially smaller in the other communicative tasks. In the \textit{happy} and \textit{angry} models, interaction effects were smaller and more heterogeneous, suggesting more localized context-dependent modulation. Speaker-level variability also differed across emotion categories, with the largest between-speaker variation observed for \textit{sad} and \textit{angry}, and comparatively lower variability for \textit{scared}. Overall, the results suggest that the emotion-recognition models responded systematically to differences in modality, communicative context, and speaker behavior in ordinary speech. While these outputs cannot be interpreted as direct indicators of speakers’ emotional states, they reveal structured variation in how emotion-related patterns are represented across modalities and communicative conditions.

\section{Discussion}

The present study investigated how emotion-related patterns emerge in ordinary German speech across different speaking tasks, and how these patterns differ between acoustic and linguistic modalities. Instead of analyzing explicitly emotional or acted speech, the study focused on model-derived emotion representations obtained from speech produced under varying communicative conditions. The findings provide insight into how emotion-related information is distributed across modalities and task contexts, even in speech that was not intended to convey specific emotional states.

A central finding concerns the role of modality. Across all emotion dimensions, the linguistic model consistently produced higher emotion-to-\textit{neutral} ratios than the acoustic model. This effect was particularly pronounced for \textit{angry} and \textit{happy}, but was observable across all categories. In contrast, the acoustic model showed a stronger tendency toward the \textit{neutral} category. This pattern may reflect several interacting factors. First, the speaking tasks in the present corpus were not designed to elicit strong or prototypical emotional expressions. As a result, explicit acoustic markers commonly associated with emotional speech may have been comparatively weak or inconsistently expressed across tasks. Since the acoustic model was trained on external emotional speech corpora containing more clearly expressed emotional categories, its tendency toward \textit{neutral} may partly reflect limited generalization to less emotionally marked speech material. At the same time, this pattern may also indicate that emotion-related information in ordinary speech is distributed more subtly and contextually than in acted or elicited emotional corpora. In the absence of strong acoustic cues, the model therefore assigns a greater proportion of probability mass to the \textit{neutral} category.

In comparison, the linguistic model produced more evenly distributed emotion profiles and exhibited relatively stable patterns across tasks. It should be noted, however, that these scores were derived from a zero-shot classification approach, which relies on general semantic associations rather than task-specific training. This suggests that lexical and semantic information may provide a more consistent signal of emotion-related meaning in task-based ordinary speech, even when prosodic cues are weak or ambiguous. At the same time, this consistency may partly reflect assumptions embedded in the model rather than direct evidence of emotional expression in the data. These findings support perspectives that treat emotion as a distributed and context-dependent phenomenon rather than as a set of discrete and clearly separable categories. Comparisons between acoustic and linguistic representations should therefore be interpreted with caution, as the two approaches rely on fundamentally different sources of information and modeling assumptions.

These findings are consistent with a growing body of research on emotion recognition in speech, which highlights the importance of integrating multiple modalities. Rather than relying exclusively on acoustic information, studies over the past two decades have increasingly shown that combining acoustic and linguistic cues leads to more robust and meaningful representations of affect \citep{schuller2018speech, atmaja2022survey}. From this perspective, the advantage of multimodal approaches is not merely additive but fundamentally complementary. Acoustic and linguistic modalities appear to compensate for each other’s limitations: when acoustic cues are ambiguous, diffuse, or difficult to discern, linguistic information can provide contextual and semantic grounding; conversely, prosodic variation may convey affective nuances even when lexical content remains relatively neutral or underspecified. At the same time, the two modalities are not necessarily expected to converge in all communicative situations. For example, lexical content may remain largely neutral, such as when speakers simply describe objects, events, or people, while the acoustic realization nevertheless conveys affective nuances through intonation, emphasis, speaking rate, or voice quality, potentially reflecting attitudes such as preference, liking, hesitation, or interpersonal stance. Conversely, emotionally loaded lexical content may sometimes be produced with comparatively neutral prosody. Differences between acoustic and linguistic representations should therefore not necessarily be interpreted as inconsistencies, but rather as reflecting distinct layers of communicative information. Differences between acoustic and linguistic representations should therefore not necessarily be interpreted as inconsistencies, but rather as reflecting the distinct types of information encoded by the two modalities. Empirical findings from multimodal systems further support this view and show consistent improvements over unimodal approaches, while simultaneously highlighting that the effectiveness of fusion depends on how information from different modalities is integrated \citep{xu2019learning}.

The multitask structure of the present dataset introduces an additional layer of complexity to this multimodal perspective. While the previous findings highlight how acoustic and linguistic modalities complement each other, the present data also make it possible to examine how this relationship varies across communicative conditions. Importantly, variability in speech does not only emerge from the distinction between acted and non-acted material, but also from differences in communicative setting, task structure, and degree of spontaneity. From this perspective, speech produced under ordinary communicative conditions is not a homogeneous category, but encompasses contexts that differ in their communicative demands and constraints. Including multiple elicitation tasks therefore provides access to different forms of speech behavior while maintaining comparable recording conditions.

The corpus used in this study included a range of elicitation tasks designed to capture different communicative conditions under controlled laboratory settings. Within this framework, task-related variation was observed across all emotion dimensions, although its magnitude was generally smaller than the overall modality effect. The extent of this variation differed by emotion category. For \textit{happy}, task effects were relatively modest, whereas \textit{sad} and \textit{scared} showed stronger and more consistent modulation across communicative contexts.

Rather than being confined to specific task types, these effects reflect systematic shifts in model-derived emotion scores across conditions. In particular, tasks involving less constrained or more narrative forms of speech, such as storytelling, picture description, and conversation, were associated with reduced \textit{neutral} scores and more differentiated probability distributions overall. This pattern suggests that less constrained communicative settings may allow for a broader distribution of emotion-related signals, even in the absence of explicitly elicited emotions. In contrast, more structured tasks such as read speech showed comparatively reduced variation, indicating a narrower distribution of model responses. Task-related variation therefore does not simply increase or decrease emotional expression uniformly, but selectively reshapes the distribution of model-derived emotion probabilities depending on the communicative context.

Importantly, the interaction between modality and task was significant across all models, indicating that acoustic and linguistic representations responded differently to contextual variation. Rather than differing only in the magnitude of task effects, the two modalities showed distinct patterns of modulation across communicative conditions. In several emotion categories, acoustic scores exhibited stronger task-related differentiation, whereas linguistic scores tended to follow more systematic and comparatively stable shifts across conditions. This pattern suggests that the modalities differ not simply in sensitivity, but also in how they distribute emotion-related probabilities across contexts. Acoustic representations showed stronger task-dependent shifts, particularly through changes in the relative weight assigned to the \textit{neutral} category and greater overall variability across communicative conditions. In contrast, linguistic representations maintained comparatively stable relative differences between emotion categories across tasks.

Beyond the fixed effects, the models also revealed systematic between-speaker variability across emotion categories. These speaker-level effects indicate that individuals differed consistently in how the models distributed emotion-related probabilities across tasks and modalities. The largest between-speaker variation was observed for \textit{sad} and \textit{angry}, whereas \textit{scared} showed comparatively lower variability.

\section{Conclusion}

This study examined how emotion-related patterns are represented in ordinary German speech across different communicative tasks and modalities. With respect to the first research question, the results showed that model-derived emotion predictions varied across speaking tasks, although the magnitude of these differences depended on the emotion category. Task effects were generally modest, but more pronounced for dimensions such as \textit{sad} and \textit{scared}, particularly in less constrained or more narrative communicative contexts.

Regarding the second research question, clear differences were observed between acoustic and linguistic modalities. Acoustic representations tended to assign a large proportion of probability mass to the \textit{neutral} category, whereas linguistic representations produced more evenly distributed emotion profiles. This pattern suggests that the two modalities capture different aspects of emotion-related information in speech. Linguistic content and acoustic realization are not necessarily expected to converge, as they may encode different communicative functions. For example, lexical content may remain relatively neutral while speakers nevertheless express affective stance, preference, emphasis, or interpersonal attitude acoustically through prosodic variation. Conversely, emotionally loaded lexical content may be produced with comparatively neutral prosody. Differences between modalities should therefore not necessarily be interpreted as inconsistencies, but rather as reflecting distinct layers of communicative information.

In relation to the third research question, variability was not uniformly distributed across emotion dimensions. While all models showed substantial between-speaker variation, the magnitude of this variability differed across categories, with \textit{sad} and \textit{angry} showing comparatively larger speaker-level differences than \textit{scared}. This suggests that some emotion-related dimensions may be more strongly shaped by stable speaker-specific tendencies than others.

The findings suggest that emotion-related model responses in ordinary speech are weakly categorical, strongly modality-dependent, and structured across multiple sources of variability. The study highlights the importance of considering modality, communicative context, and speaker-specific variation when analyzing emotion-related patterns in speech, particularly in material that is not explicitly designed to elicit emotional expression.

\section{Limitations}

The present study involves a number of methodological and interpretational limitations that should be considered when evaluating the findings.

First, the analysis is based on model-derived emotion predictions rather than ground-truth emotion annotations. The speakers’ actual emotional experiences were not independently annotated or validated. The results therefore reflect how the acoustic and linguistic models responded to the speech material, rather than directly observed emotional states.

Second, the acoustic model was trained on external emotional speech corpora, including acted and elicited emotional speech. Although an additional evaluation on the RAVDESS corpus provided an external reference point for model performance, the model remains an imperfect approximation of emotion-related information in speech. Its predictions should therefore be interpreted with caution, especially when applied to speech that is less emotionally marked than the material on which such systems are typically trained.

Third, the linguistic analysis relied on automatic transcriptions combined with zero-shot text classification. Errors in the transcription process may have affected the linguistic predictions, while the zero-shot classifier may partly reflect general semantic associations with emotion labels rather than task-specific emotional meaning in the corpus.

Finally, the dataset itself imposes limitations on the generalizability of the findings. The corpus was not designed to elicit specific emotional states, but consisted of task-based laboratory recordings, many of which were produced in monologic settings, although the researcher was present during the recording sessions as a listener. The speech material was collected under controlled laboratory conditions and includes a limited number of speakers and communicative tasks. Although the tasks were designed to capture different communicative conditions, they should not be treated as fully natural interaction. The observed patterns may therefore partly reflect the specific task structures and recording context. Future work should examine whether similar effects emerge in larger datasets, more diverse communicative situations, and corpora with independent emotion annotations.

\section{Code Availability}
The analysis code used in this study is available at \url{https://github.com/felixbur/essv26_emotionalportrayal/tree/main}. 
The statistical modeling is available at 
\url{https://doi.org/10.17605/OSF.IO/6K7GD}.





\bibliographystyle{elsarticle-harv}
\bibliography{cas-refs}

@inproceedings{Wahlster2000VerbmobilFO,
  title={Verbmobil: Foundations of Speech-to-Speech Translation},
  author={Wolfgang Wahlster},
  booktitle={Artificial Intelligence},
  year={2000},
  url={https://api.semanticscholar.org/CorpusID:265678893}
}

@article{larrouy2025sound,
  title={The sound of emotional prosody: Nearly 3 decades of research and future directions},
  author={Larrouy-Maestri, Pauline and Poeppel, David and Pell, Marc D},
  journal={Perspectives on Psychological Science},
  volume={20},
  number={4},
  pages={623--638},
  year={2025},
  publisher={Sage Publications Sage CA: Los Angeles, CA}
}

@inproceedings{zhang2023empirical,
  title={An empirical study of sentiment-enhanced pre-training for aspect-based sentiment analysis},
  author={Zhang, Yice and Yang, Yifan and Liang, Bin and Chen, Shiwei and Qin, Bing and Xu, Ruifeng},
  booktitle={Findings of the association for computational linguistics: ACL 2023},
  pages={9633--9651},
  year={2023}
}

@article{banse1996acoustic,
  title={Acoustic profiles in vocal emotion expression.},
  author={Banse, Rainer and Scherer, Klaus R},
  journal={Journal of personality and social psychology},
  volume={70},
  number={3},
  pages={614},
  year={1996},
  publisher={American Psychological Association}
}

@article{eyben2016geneva,
  title={The Geneva minimalistic acoustic parameter set (GeMAPS) for voice research and affective computing},
  author={Eyben, Florian and Scherer, Klaus R and Schuller, Bj{\"o}rn W and Sundberg, Johan and Andr{\'e}, Elisabeth and Busso, Carlos and Devillers, Laurence Y and Epps, Julien and Laukka, Petri and Narayanan, Shrikanth S and others},
  journal={IEEE transactions on affective computing},
  volume={7},
  number={2},
  pages={190--202},
  year={2016},
  publisher={IEEE}
}

@article{pell2011emotional,
  title={Emotional speech processing: Disentangling the effects of prosody and semantic cues},
  author={Pell, Marc D and Jaywant, Abhishek and Monetta, Laura and Kotz, Sonja A},
  journal={Cognition \& Emotion},
  volume={25},
  number={5},
  pages={834--853},
  year={2011},
  publisher={Taylor \& Francis}
}

@article{van2023modelling,
  title={Modelling individual and cross-cultural variation in the mapping of emotions to speech prosody},
  author={Van Rijn, Pol and Larrouy-Maestri, Pauline},
  journal={Nature Human Behaviour},
  volume={7},
  number={3},
  pages={386--396},
  year={2023},
  publisher={Nature Publishing Group UK London}
}

@inproceedings{Burkhardt2005EmoDB,
  author    = {Burkhardt, Felix and Paeschke, Astrid and Rolfes, Martin and Sendlmeier, Walter F. and Weiss, Benjamin},
  title     = {A Database of German Emotional Speech},
  booktitle = {Proceedings of the 9th European Conference on Speech Communication and Technology (INTERSPEECH 2005)},
  pages     = {1517--1520},
  year      = {2005},
  publisher = {International Speech Communication Association},
  doi       = {10.21437/Interspeech.2005-446}
}

@inproceedings{burkhardt2025emodb,
  title={EmoDB 2.0: A database of emotional speech in a world that is not black or white but grey},
  author={Burkhardt, Felix and Schr{\"u}fer, Oliver and Reichel, Uwe and Wierstorf, Hagen and Derington, Anna and Eyben, Florian and Schuller, Bj{\"o}rn W},
  booktitle={Proc. Interspeech 2025},
  pages={4488--4492},
  year={2025}
}

@article{burkhardt2025nkululeko,
  title={Nkululeko 1.0: A Python package to predict speaker characteristics with a high-level interface},
  author={Burkhardt, Felix and Atmaja, Bagus Tris},
  journal={Journal of Open Source Software},
  volume={10},
  number={115},
  pages={8049},
  year={2025}
}

@article{pell2009factors,
  title={Factors in the recognition of vocally expressed emotions: A comparison of four languages},
  author={Pell, Marc D and Paulmann, Silke and Dara, Chinar and Alasseri, Areej and Kotz, Sonja A},
  journal={Journal of Phonetics},
  volume={37},
  number={4},
  pages={417--435},
  year={2009},
  publisher={Elsevier}
}

@inproceedings{grimm2008vera,
  title={The Vera am Mittag German audio-visual emotional speech database},
  author={Grimm, Michael and Kroschel, Kristian and Narayanan, Shrikanth},
  booktitle={2008 IEEE international conference on multimedia and expo},
  pages={865--868},
  year={2008},
  organization={IEEE}
}

@article{schuller2018age,
  title={The age of artificial emotional intelligence},
  author={Schuller, Dagmar and Schuller, Bj{\"o}rn W},
  journal={Computer},
  volume={51},
  number={9},
  pages={38--46},
  year={2018},
  publisher={IEEE}
}

@article{schuller2021review,
  title={A review on five recent and near-future developments in computational processing of emotion in the human voice},
  author={Schuller, Dagmar M and Schuller, Bj{\"o}rn W},
  journal={Emotion Review},
  volume={13},
  number={1},
  pages={44--50},
  year={2021},
  publisher={Sage Publications Sage UK: London, England}
}

@incollection{faitaki2019oral,
  title={Oral language elicitation tasks in applied linguistics research},
  author={Faitaki, Faidra and Murphy, Victoria A},
  booktitle={The Routledge handbook of research methods in applied linguistics},
  pages={360--369},
  year={2019},
  publisher={Routledge}
}

@article{wagner2015defense,
  title={In defense of stylistic diversity in speech research},
  author={Wagner, Petra and Trouvain, J{\"u}rgen and Zimmerer, Frank},
  journal={Journal of Phonetics},
  volume={48},
  pages={1--12},
  year={2015},
  publisher={Elsevier}
}

@article{xu2010defense,
  title={In defense of lab speech},
  author={Xu, Yi},
  journal={Journal of phonetics},
  volume={38},
  number={3},
  pages={329--336},
  year={2010},
  publisher={Elsevier}
}

@phdthesis{Mousavi2025,
  author  = {Mousavi, Neda},
  title   = {Individual Speech Rhythm in Persian and German: An Acoustic--Cognitive Approach of Rhythm Production in Different Speaking Tasks},
  school  = {Martin-Luther-Universität Halle-Wittenberg},
  address = {Halle (Saale), Germany},
  year    = {2025},
  type    = {PhD thesis}
}

@article{scherer1986vocal,
  title={Vocal affect expression: a review and a model for future research.},
  author={Scherer, Klaus R},
  journal={Psychological bulletin},
  volume={99},
  number={2},
  pages={143},
  year={1986},
  publisher={American Psychological Association}
}

@article{murray1993toward,
  title={Toward the simulation of emotion in synthetic speech: A review of the literature on human vocal emotion},
  author={Murray, Iain R and Arnott, John L},
  journal={The Journal of the Acoustical Society of America},
  volume={93},
  number={2},
  pages={1097--1108},
  year={1993},
  publisher={Acoustical Society of America}
}

@article{cummins2015review,
  title={A review of depression and suicide risk assessment using speech analysis},
  author={Cummins, Nicholas and Scherer, Stefan and Krajewski, Jarek and Schnieder, Sebastian and Epps, Julien and Quatieri, Thomas F},
  journal={Speech communication},
  volume={71},
  pages={10--49},
  year={2015},
  publisher={Elsevier}
}

@article{eyben2010emotion,
  title={Emotion on the road—necessity, acceptance, and feasibility of affective computing in the car},
  author={Eyben, Florian and W{\"o}llmer, Martin and Poitschke, Tony and Schuller, Bj{\"o}rn and Blaschke, Christoph and F{\"a}rber, Berthold and Nguyen-Thien, Nhu},
  journal={Advances in Human-Computer Interaction},
  volume={2010},
  number={1},
  pages={263593},
  year={2010},
  publisher={Wiley Online Library}
}

@inproceedings{lakomkin2018robustness,
  title={On the robustness of speech emotion recognition for human-robot interaction with deep neural networks},
  author={Lakomkin, Egor and Zamani, Mohammad Ali and Weber, Cornelius and Magg, Sven and Wermter, Stefan},
  booktitle={2018 IEEE/RSJ International Conference on Intelligent Robots and Systems (IROS)},
  pages={854--860},
  year={2018},
  organization={IEEE}
}

@article{ekman1992argument,
  title={An argument for basic emotions},
  author={Ekman, Paul},
  journal={Cognition \& emotion},
  volume={6},
  number={3-4},
  pages={169--200},
  year={1992},
  publisher={Taylor \& Francis}
}

@article{posner2005circumplex,
  title={The circumplex model of affect: An integrative approach to affective neuroscience, cognitive development, and psychopathology},
  author={Posner, Jonathan and Russell, James A and Peterson, Bradley S},
  journal={Development and psychopathology},
  volume={17},
  number={3},
  pages={715--734},
  year={2005},
  publisher={Cambridge University Press}
}

@article{sauter2013children,
  title={Children's recognition of emotions from vocal cues},
  author={Sauter, Disa A and Panattoni, Charlotte and Happ{\'e}, Francesca},
  journal={British Journal of Developmental Psychology},
  volume={31},
  number={1},
  pages={97--113},
  year={2013},
  publisher={Wiley Online Library}
}

@article{kreibig2017understanding,
  title={Understanding mixed emotions: paradigms and measures},
  author={Kreibig, Sylvia D and Gross, James J},
  journal={Current opinion in behavioral sciences},
  volume={15},
  pages={62--71},
  year={2017},
  publisher={Elsevier}
}

@article{batliner2000desperately,
  title={Desperately seeking emotions or: Actors, wizards, and human beings},
  author={Batliner, Anton and Fischer, Kerstin and Huber, Richard and Spilker, J{\"o}rg and N{\"o}th, Elmar},
  year={2000}
}

@article{douglas2003emotional,
  title={Emotional speech: Towards a new generation of databases},
  author={Douglas-Cowie, Ellen and Campbell, Nick and Cowie, Roddy and Roach, Peter},
  journal={Speech communication},
  volume={40},
  number={1-2},
  pages={33--60},
  year={2003},
  publisher={Elsevier}
}

@article{devillers2005challenges,
  title={Challenges in real-life emotion annotation and machine learning based detection},
  author={Devillers, Laurence and Vidrascu, Laurence and Lamel, Lori},
  journal={Neural Networks},
  volume={18},
  number={4},
  pages={407--422},
  year={2005},
  publisher={Elsevier}
}

@article{plutchik2001nature,
  title={The nature of emotions: Human emotions have deep evolutionary roots, a fact that may explain their complexity and provide tools for clinical practice},
  author={Plutchik, Robert},
  journal={American scientist},
  volume={89},
  number={4},
  pages={344--350},
  year={2001},
  publisher={JSTOR}
}

@article{parada2020demos,
  title={DEMoS: An Italian emotional speech corpus: Elicitation methods, machine learning, and perception},
  author={Parada-Cabaleiro, Emilia and Costantini, Giovanni and Batliner, Anton and Schmitt, Maximilian and Schuller, Bj{\"o}rn W},
  journal={Language Resources and Evaluation},
  volume={54},
  number={2},
  pages={341--383},
  year={2020},
  publisher={Springer}
}

@article{nordstrom2019time,
  title={The time course of emotion recognition in speech and music},
  author={Nordstr{\"o}m, Henrik and Laukka, Petri},
  journal={The Journal of the Acoustical Society of America},
  volume={145},
  number={5},
  pages={3058--3074},
  year={2019},
  publisher={AIP Publishing}
}

@article{lotfian2017building,
  title={Building naturalistic emotionally balanced speech corpus by retrieving emotional speech from existing podcast recordings},
  author={Lotfian, Reza and Busso, Carlos},
  journal={IEEE Transactions on Affective Computing},
  volume={10},
  number={4},
  pages={471--483},
  year={2017},
  publisher={IEEE}
}

@unpublished{Mousavi2026Pertsch,
  author = {Mousavi, Neda},
  title  = {Pertsch: A Corpus of Persian and German Based on Different Speech Elicitation Tasks},
  note   = {Preprint: \url{https://doi.org/ 10.31234/osf.io/ya3c5_v2}},
  year   = {2026}
}

@article{schuller2018speech,
  title={Speech emotion recognition: Two decades in a nutshell, benchmarks, and ongoing trends},
  author={Schuller, Bj{\"o}rn W},
  journal={Communications of the ACM},
  volume={61},
  number={5},
  pages={90--99},
  year={2018},
  publisher={ACM New York, NY, USA}
}

@article{xu2019learning,
  title={Learning alignment for multimodal emotion recognition from speech},
  author={Xu, Haiyang and Zhang, Hui and Han, Kun and Wang, Yun and Peng, Yiping and Li, Xiangang},
  journal={arXiv preprint arXiv:1909.05645},
  year={2019}
}

@article{atmaja2022survey,
  title={Survey on bimodal speech emotion recognition from acoustic and linguistic information fusion},
  author={Atmaja, Bagus Tris and Sasou, Akira and Akagi, Masato},
  journal={Speech Communication},
  volume={140},
  pages={11--28},
  year={2022},
  publisher={Elsevier}
}

@article{chien2024differential,
  title={Differential Impacts of Monologue and Conversation on Speech Emotion Recognition},
  author={Chien, Woan-Shiuan and Upadhyay, Shreya G and Lin, Wei-Cheng and Busso, Carlos and Lee, Chi-Chun},
  journal={IEEE Transactions on Affective Computing},
  volume={16},
  number={2},
  pages={485--498},
  year={2024},
  publisher={IEEE}
}

@article{westermann1996relative,
  title={Relative effectiveness and validity of mood induction procedures: A meta-analysis},
  author={Westermann, Rainer and Spies, Kordelia and Stahl, G{\"u}nter and Hesse, Friedrich W},
  journal={European Journal of social psychology},
  volume={26},
  number={4},
  pages={557--580},
  year={1996},
  publisher={Wiley Online Library}
}

@article{labov1972some,
  title={Some principles of linguistic methodology},
  author={Labov, William},
  journal={Language in society},
  volume={1},
  number={1},
  pages={97--120},
  year={1972},
  publisher={Cambridge University Press}
}

@inproceedings{banziger2003there,
  title={Is there an emotion signature in intonational patterns? And can it be used in synthesis?},
  author={Banziger, Tanja and Morel, Michel and Scherer, Klaus R},
  booktitle={Proc. Eurospeech 2003},
  pages={1641--1644},
  year={2003}
}

@article{lima2014ear,
  title={In the ear of the beholder: how age shapes emotion processing in nonverbal vocalizations.},
  author={Lima, C{\'e}sar F and Alves, Tiago and Scott, Sophie K and Castro, S{\~a}o Lu{\'\i}s},
  journal={Emotion},
  volume={14},
  number={1},
  pages={145},
  year={2014},
  publisher={American Psychological Association}
}

@article{wermke2021melody,
  title={Melody complexity of infants’ cry and non-cry vocalisations increases across the first six months},
  author={Wermke, Kathleen and Robb, Michael P and Schluter, Philip J},
  journal={Scientific reports},
  volume={11},
  number={1},
  pages={4137},
  year={2021},
  publisher={Nature Publishing Group UK London}
}

@article{rosenblau2017emotional,
  title={Emotional prosody processing in autism spectrum disorder},
  author={Rosenblau, Gabriela and Kliemann, Dorit and Dziobek, Isabel and Heekeren, Hauke R},
  journal={Social cognitive and affective neuroscience},
  volume={12},
  number={2},
  pages={224--239},
  year={2017},
  publisher={Oxford University Press}
}

@misc{Silero_VAD,
  author = {Silero-Team},
  title = {Silero VAD: pre-trained enterprise-grade Voice Activity Detector (VAD), Number Detector and Language Classifier},
  year = {2024},
  publisher = {GitHub},
  journal = {GitHub repository},
  howpublished = {\url{https://github.com/snakers4/silero-vad}},
  commit = {insert_some_commit_here},
  email = {hello@silero.ai}
}

@inproceedings{costantini2014emovo,
  title={EMOVO corpus: an Italian emotional speech database},
  author={Costantini, Giovanni and Iaderola, Iacopo and Paoloni, Andrea and Todisco, Massimiliano and others},
  booktitle={Proceedings of the ninth international conference on language resources and evaluation (LREC'14)},
  pages={3501--3504},
  year={2014},
  organization={European Language Resources Association (ELRA)}
}

@article{wagner_dawn,
title = "Dawn of the Transformer Era in Speech Emotion Recognition: Closing the Valence Gap",
author = "Johannes Wagner and Andreas Triantafyllopoulos and Hagen Wierstorf and Maximilian Schmitt and Felix Burkhardt and Florian Eyben and Schuller, \{Bj{\"o}rn W.\}",
note = "Publisher Copyright: {\textcopyright} 1979-2012 IEEE.",
year = "2023",
month = sep,
day = "1",
doi = "10.1109/TPAMI.2023.3263585",
language = "English",
volume = "45",
pages = "10745--10759",
journal = "IEEE Transactions on Pattern Analysis and Machine Intelligence",
issn = "0162-8828",
publisher = "IEEE Computer Society",
number = "9",
}

@article{busso2025msp,
  title={The {MSP-Podcast} Corpus},
  author={Busso, Carlos and Lotfian, Reza and Sridhar, Kusha and Salman, Ali N. and Lin, Wei-Cheng and Goncalves, Lucas and Parthasarathy, Srinivas and Naini, Abinay Reddy and Leem, Seong-Gyun and Martinez-Lucas, Luz},
  journal={arXiv preprint},
  eprint={2509.09791},
  archivePrefix={arXiv},
  year={2025}
}

@manual{Rcore2026,
  title        = {R: A Language and Environment for Statistical Computing},
  author       = {{R Core Team}},
  organization = {R Foundation for Statistical Computing},
  address      = {Vienna, Austria},
  year         = {2026},
  note         = {Version 4.5.3},
  url          = {https://www.R-project.org/}
}

@article{busso2008iemocap,
  title={IEMOCAP: Interactive emotional dyadic motion capture database},
  author={Busso, Carlos and Bulut, Murtaza and Lee, Chi-Chun and Kazemzadeh, Abe and Mower, Emily and Kim, Samuel and Chang, Jeannette N and Lee, Sungbok and Narayanan, Shrikanth S},
  journal={Language resources and evaluation},
  volume={42},
  number={4},
  pages={335--359},
  year={2008},
  publisher={Springer}
}

@article{busso2016msp,
  title={MSP-IMPROV: An acted corpus of dyadic interactions to study emotion perception},
  author={Busso, Carlos and Parthasarathy, Srinivas and Burmania, Alec and AbdelWahab, Mohammed and Sadoughi, Najmeh and Provost, Emily Mower},
  journal={IEEE transactions on affective computing},
  volume={8},
  number={1},
  pages={67--80},
  year={2016},
  publisher={IEEE}
}

@article{kuznetsova2017lmertest,
  title={lmerTest package: tests in linear mixed effects models},
  author={Kuznetsova, Alexandra and Brockhoff, Per B and Christensen, Rune HB},
  journal={Journal of statistical software},
  volume={82},
  pages={1--26},
  year={2017}
}

@inproceedings{radford2023robust,
  title={Robust speech recognition via large-scale weak supervision},
  author={Radford, Alec and Kim, Jong Wook and Xu, Tao and Brockman, Greg and McLeavey, Christine and Sutskever, Ilya},
  booktitle={International conference on machine learning},
  pages={28492--28518},
  year={2023},
  organization={PMLR}
}

@inproceedings{eyben2010towards,
  title={Towards a standard set of acoustic features for the processing of emotion in speech.},
  author={Eyben, Florian and Batliner, Anton and Schuller, Bjoern},
  booktitle={Proceedings of Meetings on Acoustics},
  volume={9},
  number={1},
  pages={060006},
  year={2010},
  organization={Acoustical Society of America}
}

@article{livingstone2018ryerson,
  title={The Ryerson Audio-Visual Database of Emotional Speech and Song (RAVDESS): A dynamic, multimodal set of facial and vocal expressions in North American English},
  author={Livingstone, Steven R and Russo, Frank A},
  journal={PloS one},
  volume={13},
  number={5},
  pages={e0196391},
  year={2018},
  publisher={Public Library of Science}
}

@article{kossaifi2019sewa,
  title={Sewa db: A rich database for audio-visual emotion and sentiment research in the wild},
  author={Kossaifi, Jean and Walecki, Robert and Panagakis, Yannis and Shen, Jie and Schmitt, Maximilian and Ringeval, Fabien and Han, Jing and Pandit, Vedhas and Toisoul, Antoine and Schuller, Bj{\"o}rn and others},
  journal={IEEE transactions on pattern analysis and machine intelligence},
  volume={43},
  number={3},
  pages={1022--1040},
  year={2019},
  publisher={IEEE}
}

@article{bates2015lme4,
  title={Fitting linear mixed-effects models using lme4},
  author={Bates, Douglas and M{\"a}chler, Martin and Bolker, Ben and Walker, Steve},
  journal={Journal of Statistical Software},
  volume={67},
  number={1},
  pages={1--48},
  year={2015},
  doi={10.18637/jss.v067.i01}
}

@article{martinez2020msp,
  title={The MSP-conversation corpus},
  author={Martinez-Lucas, Luz and Abdelwahab, Mohammed and Busso, Carlos},
  journal={Interspeech 2020},
  year={2020}
}

@manual{Rstudio2026,
  title        = {RStudio: Integrated Development Environment for R},
  author       = {{RStudio}},
  organization = {Posit Software, PBC},
  address      = {Boston, MA},
  year         = {2026},
  note         = {Version 2026.01.1+403},
  url          = {https://posit.co/}
}

@inproceedings{zhang2024sentiment,
  title={Sentiment Analysis in the Era of Large Language Models: A Reality Check},
  author={Zhang, Wenxuan and Deng, Yue and Liu, Bing and Pan, Sinno and Bing, Lidong},
  booktitle={Findings of the Association for Computational Linguistics: NAACL 2024},
  year={2024},
  pages={3881--3906},
  publisher={Association for Computational Linguistics},
  doi={10.18653/v1/2024.findings-naacl.246},
  url={https://aclanthology.org/2024.findings-naacl.246/}
}
\end{document}